%% file: main.tex
\documentclass[sigconf,10pt,nonacm]{acmart}

\input{preamble}
\input{results_macros}

\setcopyright{none}
\renewcommand\footnotetextcopyrightpermission[1]{}
\hypersetup{draft}
\usepackage{mathtools}
\usepackage{subcaption}
\usepackage{iftex}
\ifLuaTeX
  \usepackage{luatexja}
  \usepackage[haranoaji,nfssonly]{luatexja-preset}
\fi

\title{Experimental Evaluation of AoA and ToF Estimation from 5G SRS Using a COTS Smartphone and an O-RU}

\author{Masaki Nishimura}
\affiliation{\institution{The University of Osaka}\country{Japan}}
\author{Shunsuke Saruwatari}
\affiliation{\institution{The University of Osaka}\country{Japan}}
\author{Yuto Aono}
\affiliation{\institution{The University of Osaka}\country{Japan}}
\author{Shunpei Yamaguchi}
\affiliation{\institution{Hiroshima City University}\country{Japan}}
\author{William Hunter}
\affiliation{\institution{University of California San Diego}\country{USA}}
\author{Ali Mamaghani}
\affiliation{\institution{University of California San Diego}\country{USA}}
\author{Qingyuan (Pearson) Zheng}
\affiliation{\institution{University of California San Diego}\country{USA}}
\author{Tomoki Murakami}
\affiliation{\institution{NTT Access Network Service Systems Laboratories}\country{Japan}}
\author{Yuki Koizumi}
\affiliation{\institution{The University of Osaka}\country{Japan}}
\author{Dinesh Bharadia}
\affiliation{\institution{University of California San Diego}\country{USA}}
\renewcommand{\shortauthors}{M. Nishimura et al.}
\input{author_layout_01}

\begin{document}
\input{00_abstract/abstract_06}
\maketitle

\input{01_introduction/introduction_07}
\input{02_relatedwork/related_01}
\input{03_system/system_09}
\input{04_evaluation/eval_07}
\input{05_conclusion/conclusion_03}

\begin{acks}
This work was supported by JSPS KAKENHI (Grant Nos. JP23H00470 and JP25K22803), JST ASPIRE (Grant No. JPMJAP2432), JST CRONOS (Grant No. JPMJCS26K4), NTT Laboratories, and NEC.
\end{acks}

\bibliographystyle{ACM-Reference-Format}
\bibliography{oairan26_02}
\end{document}

%% file: preamble.tex
\usepackage{graphicx} % Required for inserting images
\usepackage{xspace}
\usepackage{url}
\usepackage{multirow}
\usepackage{cancel}
\usepackage{hyperref}
\usepackage{algorithmic}
\usepackage{algorithm}
\usepackage{siunitx}
\usepackage{mwe}
\usepackage{cleveref}
\usepackage{enumitem}

\usepackage{xcolor}
\colorlet{red}{black}

\crefname{figure}{Fig.}{Figs.}
\crefname{section}{Sec.}{Sec.}
\crefname{table}{Tab.}{Tab.}

\renewcommand{\iota}{\textsl{j}\xspace}
\usepackage{etoolbox}
\apptocmd\normalsize{%
 \abovedisplayskip=2pt plus 2pt minus 2pt
 \abovedisplayshortskip=2pt plus 2pt
 \belowdisplayskip=2pt plus 2pt minus 2pt
 \belowdisplayshortskip=2pt plus 2pt minus 2pt
}{}{}

\usepackage[skip=0pt]{subcaption}

\makeatletter
\def\ACM@checksectioning#1{}
\makeatother

\usepackage[explicit,noindentafter]{titlesec}
\titlespacing\section{3pt}{4pt plus 2pt minus 2pt}{1pt plus 2pt minus 2pt}
\titlespacing\subsection{3pt}{4pt plus 2pt minus 2pt}{1pt plus 2pt minus 2pt}
\titlespacing\subsubsection{3pt}{4pt plus 2pt minus 2pt}{1pt plus 2pt minus 2pt}

%% file: results_macros.tex
\newcommand{\AoAMusicCalFull}{23.14}
\newcommand{\AoAMusicCalCentral}{11.29}
\newcommand{\AoAFftCalFull}{21.59}
\newcommand{\AoAFftCalCentral}{11.66}
\newcommand{\AoAMusicUncalFull}{49.62}
\newcommand{\AoAMusicUncalCentral}{39.03}
\newcommand{\AoAFftUncalFull}{58.07}
\newcommand{\AoAFftUncalCentral}{46.75}
\newcommand{\ToFMusicCalCorr}{0.817}
\newcommand{\ToFMusicCalMae}{2.04}

\newcommand{\ToFFftCalCorr}{0.832}
\newcommand{\ToFFftCalMae}{1.58}

\newcommand{\ToFMusicUncalCorr}{0.759}
\newcommand{\ToFMusicUncalMae}{2.04}

\newcommand{\ToFFftUncalCorr}{0.823}
\newcommand{\ToFFftUncalMae}{1.56}

%% file: author_layout_01.tex
\newcommand{\arxivAuthorName}[2]{#1\textsuperscript{#2}}
\newcommand{\arxivAffiliation}[2]{\textsuperscript{#1}#2}
\makeatletter
\@ifundefined{@mkauthors@iii}{%
  \PackageError{arxiv-author-layout}{Unsupported acmart author renderer}{Use the supplied acmart.cls.}%
}{%
  \renewcommand{\@mkauthors@iii}{%
    \global\setbox\mktitle@bx=\vbox{%
      \hsize=\textwidth
      \unvbox\mktitle@bx
      \par\medskip
      \noindent\parbox{\textwidth}{%
        \centering
        \normalfont\fontsize{10}{12}\selectfont
        \arxivAuthorName{Masaki Nishimura}{1},\enspace
        \arxivAuthorName{Shunsuke Saruwatari}{1},\enspace
        \arxivAuthorName{Yuto Aono}{1},\enspace
        \arxivAuthorName{Shunpei Yamaguchi}{2},\enspace
        \arxivAuthorName{William Hunter}{3},\par
        \arxivAuthorName{Ali Mamaghani}{3},\enspace
        \arxivAuthorName{Qingyuan (Pearson) Zheng}{3},\enspace
        \arxivAuthorName{Tomoki Murakami}{4},\enspace
        \arxivAuthorName{Yuki Koizumi}{1},\enspace
        and \arxivAuthorName{Dinesh Bharadia}{3}\par
        \smallskip
        \arxivAffiliation{1}{The University of Osaka, Japan}\quad
        \arxivAffiliation{2}{Hiroshima City University, Japan}\par
        \arxivAffiliation{3}{University of California San Diego, USA}\quad
        \arxivAffiliation{4}{NTT Access Network Service Systems Laboratories, Japan}\par
      }%
      \par\bigskip
    }%
  }%
}
\makeatother

%% file: 00_abstract/abstract_06.tex
\begin{abstract}
We present an end-to-end pipeline for extracting propagation parameters from uplink SRS-derived CSI using a COTS smartphone and a COTS O-RU in an O-RAN Split~7.2 testbed running the srsRAN Project at a 4.101~GHz center frequency with a 100~MHz channel bandwidth in the 5G NR n77 band.
The pipeline compensates for phase offsets among the O-RU receive RF chains through wired splitter calibration and applies 2D MUSIC and 2D FFT to estimate AoA and relative ToF.
In an indoor office environment, splitter calibration reduces the mean absolute AoA error within \(-30^\circ\) to \(30^\circ\) from \(\AoAMusicUncalCentral^\circ\)/\(\AoAFftUncalCentral^\circ\) to \(\AoAMusicCalCentral^\circ\)/\(\AoAFftCalCentral^\circ\) for 2D MUSIC/2D FFT, respectively.
With splitter calibration, comparisons with theoretical ToF variations yield offset-aligned distance mean absolute errors of \ToFMusicCalMae\,m and \ToFFftCalMae\,m for 2D MUSIC and 2D FFT, respectively.
\end{abstract}

%% file: 01_introduction/introduction_07.tex
\section{Introduction}

Artificial Intelligence for Radio Access Networks (AI-RAN) and Integrated Sensing and Communication (ISAC) are emerging as key capabilities of future cellular networks.
AI-RAN aims to enhance the operation and control of RANs using artificial intelligence, while ISAC enables cellular infrastructure to acquire information about users, objects, and radio environments by reusing communication signals for sensing.
The sensing information provided by ISAC can therefore serve as an important input to AI-RAN, supporting applications such as localization, environment mapping, mobility tracking, and context-aware radio control
\cite{liu2022isac_jsac}.
Existing 5G RANs provide a practical platform for investigating these capabilities before dedicated 6G systems become widely available.

Wireless sensing based on Channel State Information (CSI) has been extensively studied in Wi-Fi systems
\cite{tan2022commodity,uchiyama2021survey}.
Prior work has shown that phase and amplitude variations in Wi-Fi CSI can reveal human activity, object states, and propagation parameters such as Angle of Arrival (AoA) and Time of Flight (ToF)
\cite{kotaru2015spotfi,vasisht2016chronos}.
However, these methods rely on Wi-Fi-specific signal structures, hardware, and CSI acquisition mechanisms.

Translating CSI-based sensing from Wi-Fi to 5G requires more than selecting an appropriate reference signal.
A practical end-to-end system must expose channel measurements from the RAN, preserve their antenna- and frequency-domain phase information, compensate for hardware-dependent distortions, and determine which propagation parameters can be recovered from the calibrated measurements.

Among the reference signals available in 5G NR, the uplink Sounding Reference Signal (SRS) is particularly attractive for sensing because it provides periodic, wideband channel measurements at the base station.
Its phase variation across receive antennas contains angular information, whereas its phase variation across frequency contains delay information.
However, obtaining phase-consistent SRS-derived CSI from a practical COTS RAN requires access to per-antenna channel estimates and calibration of the receive RF chains.

Prior studies have explored sensing and localization using several 5G NR reference signals, including SSB, PRS, and uplink SRS, through simulations, software-defined radios, and experimental base-station systems
\cite{abratkiewicz2023ssb,wei2023_prs_sensing,sun2021srs3d,pan2022jointdoatoa,xhafa2025aoacalibration,mundlamuri2024rtt,bernazzoli2025oranranging}.
However, few studies have demonstrated an end-to-end pipeline that acquires and calibrates SRS-derived CSI and extracts both AoA and ToF using a COTS smartphone and a COTS O-RU in an O-RAN Split~7.2 system.

This paper investigates whether AoA and relative ToF can be extracted from uplink SRS-derived CSI in a practical 5G system using a COTS smartphone and a COTS O-RAN Radio Unit (O-RU).
We construct an O-RAN Split~7.2 testbed operating in the 5G NR n77 band with a center frequency of 4.101~GHz, a channel bandwidth of 100~MHz, and a subcarrier spacing of 30~kHz.
The O-DU/O-CU runs the srsRAN Project, whose source code we extend to extract and export per-antenna, per-frequency CSI computed from uplink SRS received through the COTS O-RU.
We transfer the extracted CSI to an external analysis server, compensate for antenna- and frequency-dependent phase offsets among the O-RU receive RF chains through wired splitter calibration, and apply two-dimensional Multiple Signal Classification (2D MUSIC) and a two-dimensional Fast Fourier Transform (2D FFT) to estimate AoA and relative ToF.

Experiments in an indoor office environment show that the estimated AoA follows changes in the smartphone angle and that the estimated relative ToF follows changes in the transmitter--receiver distance.
Over the reference-AoA range from $-30^{\circ}$ to $30^{\circ}$, splitter calibration reduces the Mean Absolute Error (MAE) from $\AoAMusicUncalCentral^{\circ}$ to $\AoAMusicCalCentral^{\circ}$ for 2D MUSIC and from $\AoAFftUncalCentral^{\circ}$ to $\AoAFftCalCentral^{\circ}$ for 2D FFT.
With splitter calibration, comparisons with theoretical ToF variations yield offset-aligned distance MAEs of $\ToFMusicCalMae$\,m and $\ToFFftCalMae$\,m for 2D MUSIC and 2D FFT, respectively.

The main contributions of this paper are as follows:
\begin{itemize}
    \item We design and implement an end-to-end measurement pipeline for a 100-MHz O-RAN Split~7.2 testbed in the 5G NR n77 band.
    By extending the srsRAN Project source code, the pipeline extracts and exports per-antenna, per-frequency CSI from uplink SRS transmitted by a COTS smartphone and received through a COTS O-RU.

    \item We characterize antenna-dependent and frequency-dependent phase offsets among the receive RF chains of a COTS O-RU and apply wired splitter calibration to compensate for these hardware-induced distortions.

    \item We experimentally demonstrate that 2D MUSIC and 2D FFT applied to calibrated SRS-derived CSI can track changes in AoA and relative ToF as the smartphone angle and transmitter--receiver distance vary.
\end{itemize}

%% file: 02_relatedwork/related_01.tex
\section{Related Work}

\noindent\textbf{Wi-Fi CSI-based wireless sensing.}
Wireless sensing using Wi-Fi CSI has been widely studied for diverse applications \cite{tan2022commodity}.
Wi-Fi CSI has been used for human sensing \cite{wang2015carm,zheng2019widar3,jiang2020wipose,wang2020phasebeat} and object-state detection \cite{ohara2017imwut_objects}.

Localization using Wi-Fi CSI has led to methods that estimate propagation parameters such as AoA and ToF and extract propagation components useful for localization.
SpotFi \cite{kotaru2015spotfi} jointly estimates AoA and ToF using 2D MUSIC to identify the direct path.
Chronos \cite{vasisht2016chronos} combines measurements across multiple Wi-Fi channels to estimate absolute ToF.
mD-Track \cite{xie2019mdtrack} jointly estimates multiple propagation parameters to separate propagation paths.
DLoc \cite{ayyalasomayajula2020dloc} constructs an AoA--ToF likelihood heatmap using a 2D FFT and uses it for deep-learning-based localization.

However, CSI acquired from COTS Wi-Fi devices contains distortions caused by synchronization errors and hardware implementation.
Synchronization errors produce a common phase rotation across packets and a phase slope across subcarriers \cite{kotaru2015spotfi,vasisht2016chronos}.
Moreover, differences in phase response among RF chains and baseband processing distort the CSI phase across antennas or frequencies \cite{xie2019mdtrack,jiang2022eliminating}.
Consequently, existing methods calibrate CSI before estimating AoA and ToF \cite{kotaru2015spotfi,vasisht2016chronos,xie2019mdtrack}.
Because these calibration methods assume synchronization and CSI acquisition mechanisms specific to Wi-Fi, they are not necessarily transferable to 5G environments with different air interfaces and hardware configurations.

\noindent\textbf{5G NR-based wireless sensing.}
Research on 5G NR has investigated the use of existing reference signals for wireless sensing.
Detection and ranging using the Synchronization Signal Block (SSB) and the Physical Broadcast Channel (PBCH) Demodulation Reference Signal (DMRS) \cite{abratkiewicz2023ssb,chen2022carrierphase}, as well as range and velocity estimation using the Positioning Reference Signal (PRS), have been investigated \cite{wei2023_prs_sensing}.
Localization using CSI obtained from COTS 5G NR equipment has also been reported \cite{ruan2023ipos5g}.

Angle and delay estimation using uplink SRS has also been investigated through simulations and experiments with physical hardware.
Single-base-station localization using SRS-derived channel information has been evaluated through simulations \cite{sun2021srs3d}.
Joint Direction of Arrival (DoA) and Time of Arrival (ToA) estimation using SRS acquired from a 5G base station has been studied \cite{pan2022jointdoatoa}, and AoA estimation and antenna calibration have been evaluated experimentally using a Universal Software Radio Peripheral (USRP) \cite{xhafa2025aoacalibration}.
Round-Trip Time (RTT) estimation using OpenAirInterface (OAI) \cite{mundlamuri2024rtt} and uplink ranging in an O-RAN deployment \cite{bernazzoli2025oranranging} have also been reported.

These studies show that angle or delay information can be obtained from existing 5G signals.
However, the hardware and Radio Access Network configurations differ among studies.
In particular, few experimental studies have evaluated both AoA and ToF from the same SRS-derived CSI measurements in an O-RAN Split~7.2 testbed using a COTS UE and a COTS O-RU while compensating for phase offsets among the O-RU receive RF chains.
In contrast, this paper constructs a 5G testbed compliant with O-RAN Split~7.2 using a COTS UE and a COTS O-RU and evaluates the feasibility of extracting AoA and ToF from uplink SRS-derived CSI using physical hardware.

%% file: 03_system/system_09.tex
\section{AoA and ToF Estimation Using 5G SRS}

\subsection{System Overview}

\begin{figure}[tbp]
  \centering
  \includegraphics[width=\linewidth]{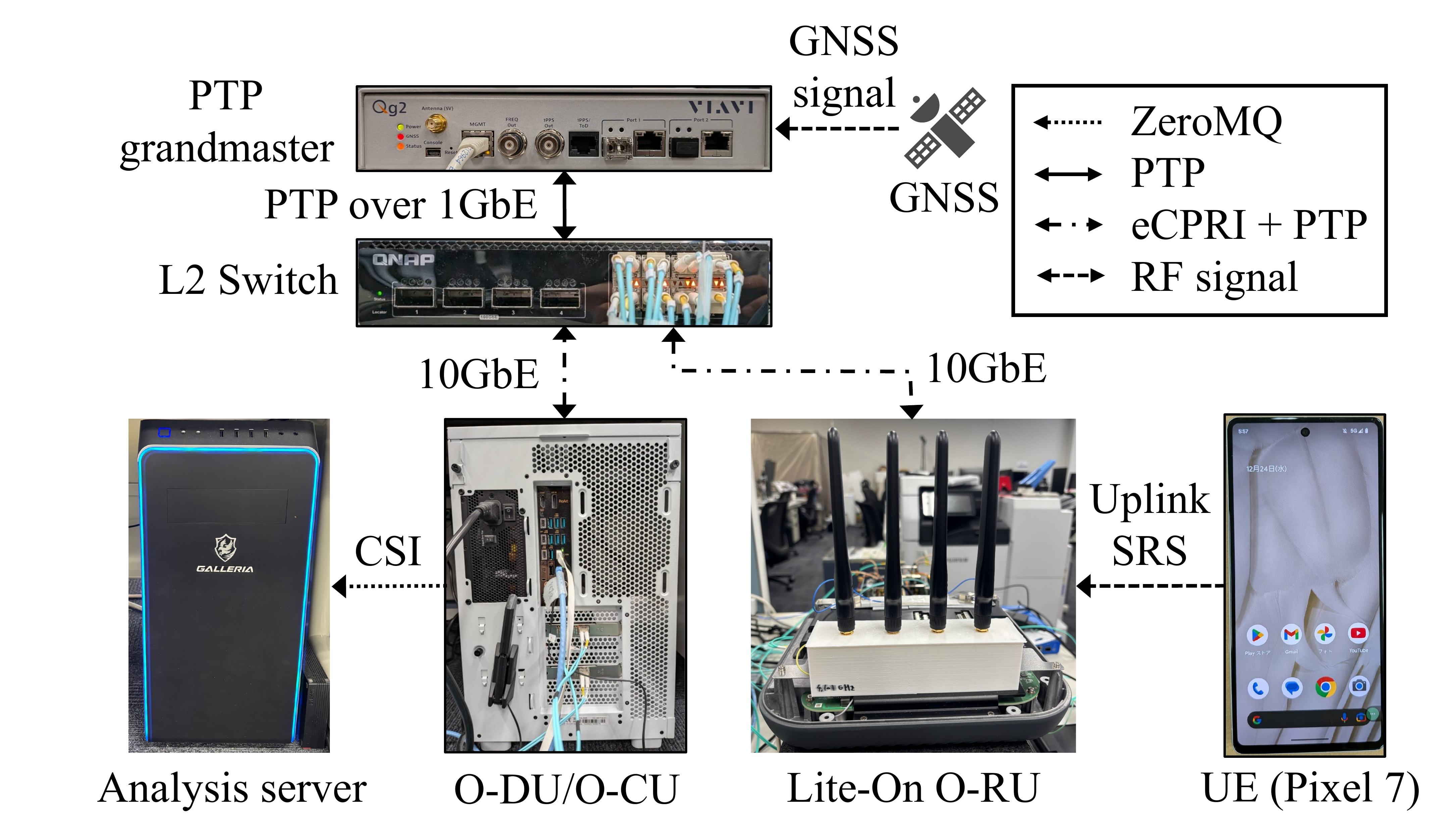}
  \caption{Overview of the AoA and ToF estimation system using 5G SRS.}
  \label{fig:system_tof_aoa_estimation}
\end{figure}

This paper constructs a system that estimates AoA and ToF from uplink SRS using a COTS UE and a COTS O-RU.
Fig.~\ref{fig:system_tof_aoa_estimation} presents an overview of the proposed system.
The system employs an O-RAN Split~7.2 architecture.
In Split~7.2, the O-RU performs RF and lower Physical Layer (PHY) processing, whereas the O-RAN Distributed Unit (O-DU) performs higher-PHY processing.
The O-RAN Central Unit (O-CU) performs protocol processing above the O-DU.
The O-DU and O-RU are connected through a Layer 2 (L2) switch.
A Precision Time Protocol (PTP) grandmaster distributes time obtained from a Global Navigation Satellite System (GNSS) to the O-DU/O-CU host and the O-RU.

The O-RU receives the uplink SRS transmitted by the UE and forwards uplink frequency-domain complex samples to the O-DU over the O-RAN fronthaul.
The O-DU performs channel estimation on the received SRS to compute CSI.
The computed CSI is transferred to an analysis server through ZeroMQ.
The analysis server applies splitter calibration to the CSI and then estimates AoA and ToF.

\subsection{SRS-Derived CSI Extraction}

This paper extends the receive processing of the srsRAN Project running on the O-RAN Distributed Unit (O-DU) in an O-RAN Split~7.2 architecture to extract CSI for each transmit--receive antenna pair from the SRS transmitted by the UE.
The srsRAN Project processes the SRS according to the SRS sequence generation and resource mapping specified in 3rd Generation Partnership Project (3GPP) Technical Specification (TS) 38.211 \cite{3gpp2022TS138211}.
For each SRS occasion, i.e., one SRS transmission opportunity, the extraction process generates a complex frequency-domain channel and outputs it to an external process.

Within one SRS occasion, the SRS is mapped across \(N_{\mathrm{sym}}\) Orthogonal Frequency-Division Multiplexing (OFDM) symbols in a slot.
Within each OFDM symbol, the SRS follows a comb pattern that occupies uniformly spaced subcarriers along the frequency axis.
Let \(K_{\mathrm{comb}}\) denote the number of subcarriers between adjacent observed SRS tones.
Let \(\ell_j\), \(j=0,1,\ldots,N_{\mathrm{sym}}-1\), denote the index of an OFDM symbol carrying the SRS.
Given the starting subcarrier position \(n_0\) and the number of observed SRS tones \(K\) in the SRS configuration used in this experiment, the subcarrier index \(n_k\) carrying the SRS is given by
\begin{equation}
  n_k
  =
  n_0+kK_{\mathrm{comb}},
  \qquad
  k=0,1,\ldots,K-1.
  \label{eq:srs_subcarrier_indices}
\end{equation}
Thus, within one SRS occasion, the SRS occupies \(N_{\mathrm{sym}}K\) coordinates \((n_k,\ell_j)\) on the resource grid.

The Physical Layer (PHY) processing at the O-DU extracts each SRS resource element specified by Eq.~\eqref{eq:srs_subcarrier_indices} from the resource grid after OFDM demodulation.
Let \(y_{r,p}[k]\) denote the received value at receive antenna \(r\), transmit antenna port \(p\), and observed SRS tone \(k\).

Using the known unit-magnitude SRS sequence \(s_p[k]\), the O-DU computes the Least Squares (LS) channel estimate as
\begin{equation}
  \hat{H}_{r,p}[k]
  =
  y_{r,p}[k]s_p^{*}[k].
  \label{eq:srs_ls_channel_estimation_unit_amplitude}
\end{equation}
The resulting \(\hat{H}_{r,p}[k]\) is the frequency-domain CSI for transmit--receive antenna pair \((r,p)\).
Finally, the CSI is transferred to the analysis server through ZeroMQ for subsequent AoA and ToF estimation.
For subsequent analysis, the exported CSI is reconstructed to its state before the SRS estimator's receiver-side timing-alignment compensation.
% Contributor section

\subsection{AoA and ToF Estimation Method}
AoA and ToF are jointly estimated from the calibrated receive-antenna\(\times\)observed-SRS-tone CSI.
The receive antenna array is modeled as a Uniform Linear Array (ULA) with element spacing \(d\), and a single-path signal is assumed to arrive as a plane wave from the far field.
For receive antenna index \(m=0,1,\ldots,M-1\) and observed SRS tone index \(k=0,1,\ldots,K-1\), the steering-vector element for AoA \(\theta\) and delay \(\tau\) is given by
\begin{equation}
  a_{m,k}(\theta, \tau)
  =
  \exp\!\left[
    -\mathrm{j}2\pi
    \left(
      \frac{m d \sin\theta}{\lambda}
      +
      k\Delta f_{\mathrm{SRS}}\tau
    \right)
  \right].
  \label{eq:aoa_tof_steering_vector}
\end{equation}
Here, \(\theta\) is the AoA measured with \(0^\circ\) normal to the antenna array, \(\lambda\) is the wavelength at the center frequency, and \(\Delta f_{\mathrm{SRS}}\) is the spacing between observed SRS tones.
This paper uses 2D MUSIC and 2D FFT as representative existing signal-processing methods for extracting AoA and ToF from phase variations in CSI across antennas and frequencies.

\begin{figure}[tbp]
  \centering
  \begin{subfigure}[b]{0.49\linewidth}
    \centering
    \includegraphics[width=\linewidth]{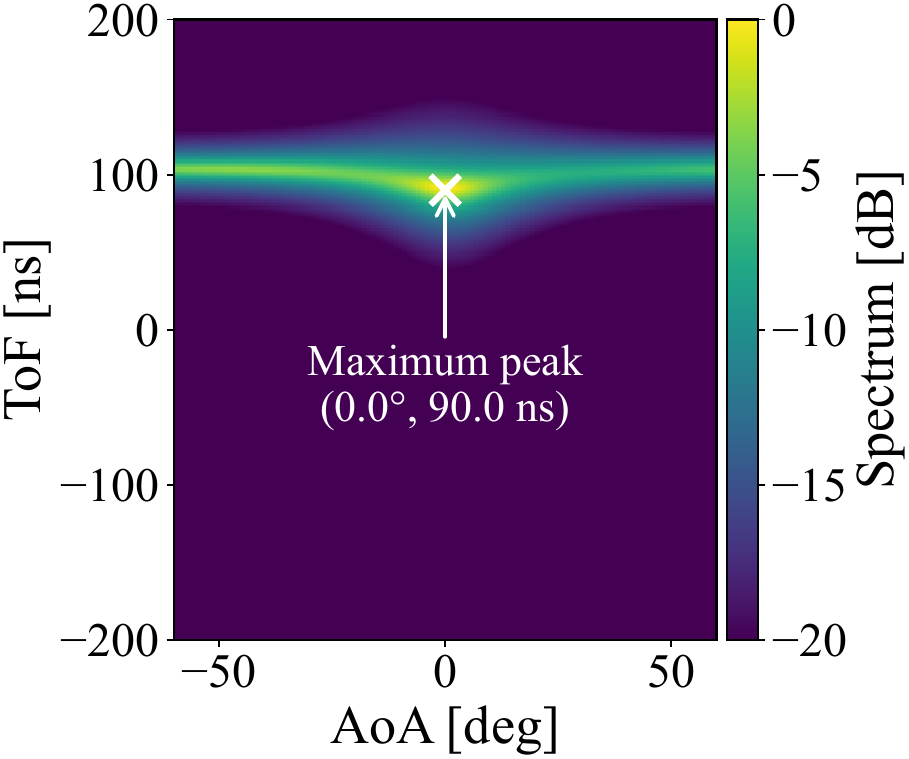}
    \caption{2D MUSIC}
    \label{fig:2d_music_heatmap}
  \end{subfigure}
  \hfill
  \begin{subfigure}[b]{0.49\linewidth}
    \centering
    \includegraphics[width=\linewidth]{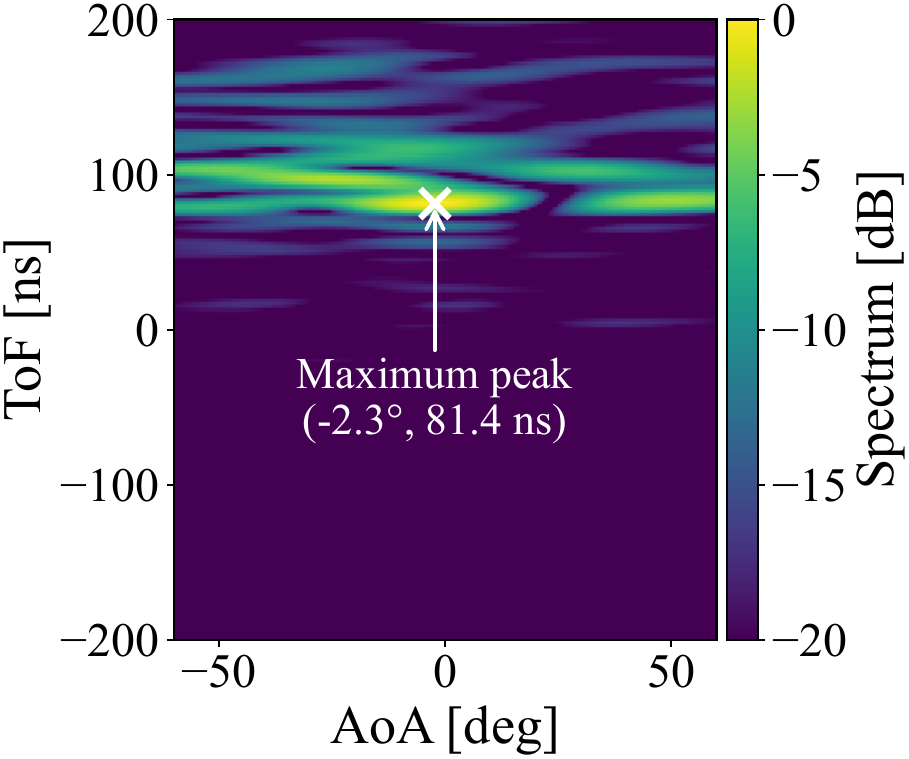}
    \caption{2D FFT}
    \label{fig:2d_fft_heatmap}
  \end{subfigure}
  \caption{Examples of AoA--ToF distributions obtained from one SRS occasion.
  The white crosses indicate the dominant peak identified by each method.}
  \label{fig:aoa_tof_heatmaps}
\end{figure}

\noindent\textbf{2D MUSIC.}
For each SRS occasion, pseudo-snapshots \(\boldsymbol{x}_j\) are
generated by vectorizing overlapping
\(M_{\mathrm{s}}\times K_{\mathrm{s}}\) windows extracted from the
calibrated CSI matrix
\(\widetilde{\boldsymbol{H}}\in\mathbb{C}^{M\times K}\), where \(M\)
and \(K\) denote the numbers of receive antennas and observed SRS
tones, respectively.
We use \(M_{\mathrm{s}}=2\), \(K_{\mathrm{s}}=15\), and set the
signal-subspace dimension to \(d_{\mathrm{s}}=3\) for all evaluation
conditions.
Given \(J\) pseudo-snapshots, the covariance matrix is computed from
their normalized outer products as
\begin{equation}
  \boldsymbol{R}
  =
  \frac{1}{J}
  \sum_{j=1}^{J}
  \frac{\boldsymbol{x}_j\boldsymbol{x}_j^{\mathrm{H}}}
       {\lVert\boldsymbol{x}_j\rVert_2^2}.
  \label{eq:music_covariance_matrix}
\end{equation}
The covariance matrix is eigendecomposed, and the eigenvectors
associated with the \(d_{\mathrm{s}}\) largest eigenvalues span the
signal subspace, while the remaining eigenvectors form the noise
subspace \(\boldsymbol{E}_{\mathrm{N}}\).
For the steering vector \(\boldsymbol{a}(\theta,\tau)\), the
AoA--ToF pseudospectrum is computed as
\begin{equation}
  P_{\mathrm{MUSIC}}(\theta, \tau)
  =
  \frac{1}
  {\boldsymbol{a}^{\mathrm{H}}(\theta, \tau)
   \boldsymbol{E}_{\mathrm{N}}
   \boldsymbol{E}_{\mathrm{N}}^{\mathrm{H}}
   \boldsymbol{a}(\theta, \tau)}.
  \label{eq:two_dimensional_music}
\end{equation}
The pseudospectrum is evaluated over predefined AoA and ToF search
grids, and its maximum is selected as the estimate for each
SRS occasion.
Fig.~\ref{fig:aoa_tof_heatmaps}(\subref{fig:2d_music_heatmap})
shows an example, where the white cross indicates the selected AoA--ToF estimate.

\noindent\textbf{2D FFT.}
The 2D FFT first applies an inverse Fourier transform along the frequency dimension to decompose the CSI into components at different relative delays and then applies a Fourier transform along the antenna dimension to decompose it into components from different angles of arrival.
Given an element \(\widetilde{H}_{m}[k]\) of the calibrated CSI matrix \(\widetilde{\boldsymbol{H}}\), the 2D FFT power map is given by
\begin{equation}
  P_{\mathrm{FFT}}(q, r)
  =
  \left\lvert
    \mathcal{F}_{m}
    \left\{
      \mathcal{F}^{-1}_{k}
      \left\{
        \widetilde{H}_{m}[k]
      \right\}
    \right\}
  \right\rvert^2.
  \label{eq:two_dimensional_fft}
\end{equation}
Here, \(q\) and \(r\) are the output indices of the inverse Fourier transform along the frequency dimension and the Fourier transform along the antenna dimension, respectively.
The implementation uses \(N_{\tau}=4096\) points for the inverse Fourier transform along the frequency dimension and \(N_{\theta}=256\) points for the Fourier transform along the antenna dimension, zero-padding the input CSI along both dimensions.
Because the inverse Fourier transform along the frequency dimension gives a delay-axis grid spacing of \(\Delta\tau=1/(N_{\tau}\Delta f_{\mathrm{SRS}})\), output index \(q\) is mapped to relative delay \(\tau_q=q\Delta\tau\).
The Fourier-transform output along the antenna dimension represents a discretized normalized spatial frequency; hence, each output index is converted to AoA according to the ULA relationship \(u=d\sin\theta/\lambda\).
This paper takes the pair of output indices that maximizes the power in Eq.~\eqref{eq:two_dimensional_fft} as the AoA and ToF estimates for each SRS occasion.
Fig.~\ref{fig:aoa_tof_heatmaps}(\subref{fig:2d_fft_heatmap}) shows an example of the 2D FFT power map obtained from the same SRS occasion.
The white cross marks the location of the maximum power, whose AoA and ToF are used as the estimates.

\subsection{System Setup}

\noindent\textbf{Hardware Configuration.}
The experiments used the O-RAN Split~7.2 testbed and analysis server shown in Fig.~\ref{fig:system_tof_aoa_estimation}.
The PTP grandmaster was a Viavi Solutions Qg2.
The L2 switch was a QNAP QSW-M7308R-4X.
The O-DU/O-CU host was a general-purpose server equipped with an AMD Ryzen 9 7900X, 64\,GB of memory, an Intel E810-XXV Network Interface Card (NIC), and Ubuntu 24.04.3 Long-Term Support (LTS).
The O-RU was a Lite-On FF-RFI078I4.
The UE was a Google Pixel 7.
The analysis server was a general-purpose server equipped with an Intel Core i9-10850K, 128\,GB of memory, a Realtek RTL8111H NIC, and Ubuntu 24.04.3 LTS.
The base-station software was the srsRAN Project \cite{srs_ran_documentation}.

The radio configuration used a center frequency of 4.101\,GHz, a channel bandwidth of 100\,MHz, and a subcarrier spacing of 30\,kHz.
The SRS uses a comb-4 configuration with 816 observed tones spaced by 120\,kHz.
The SRS was transmitted from one UE transmit port at 10\,ms intervals, and CSI was acquired by the four O-RU receive antennas.

The O-RU receive antenna array was a four-element ULA with 3.6\,cm spacing to suppress AoA ambiguity caused by spatial aliasing.
Each receive antenna was an Antenova SREL062-IPP.
Because the half-wavelength at the 4.101\,GHz center frequency is approximately 3.66\,cm, the antenna spacing was set to 3.6\,cm, which is no greater than half a wavelength.
All evaluations were conducted in an indoor office environment.

\begin{figure}[tbp]
  \centering
  \includegraphics[width=\linewidth]{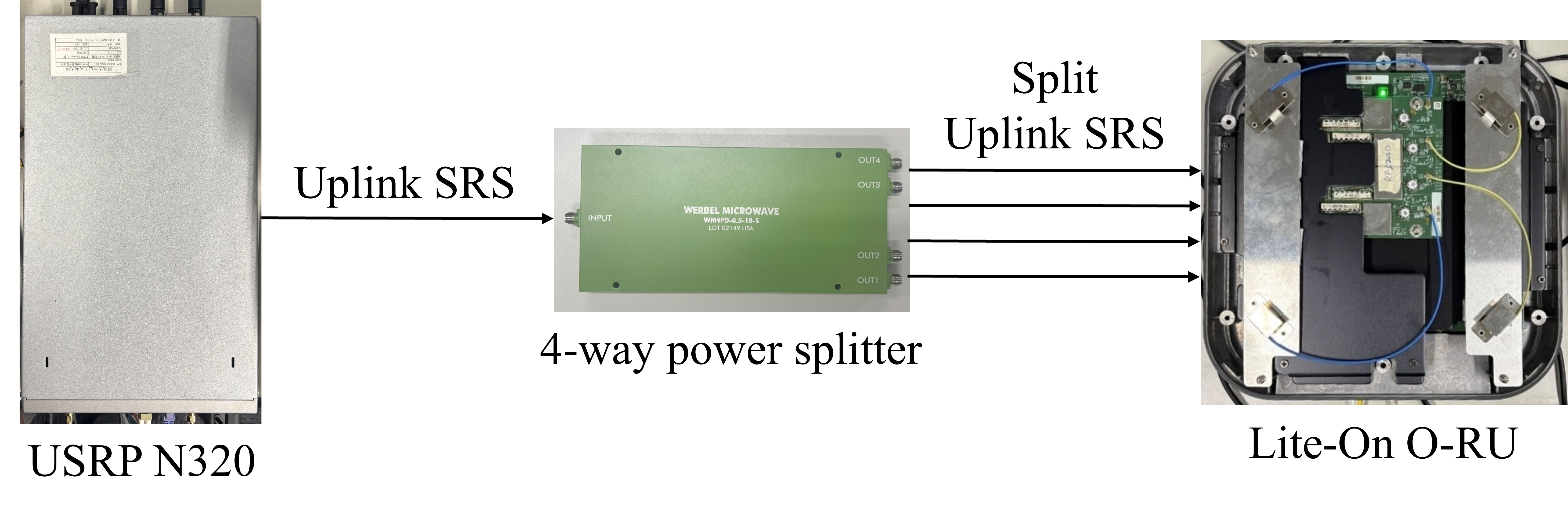}
  \caption{Splitter-calibration setup.
  A four-way power splitter divides the uplink SRS transmitted by a USRP N320 running the OAI software UE and feeds it to the four O-RU receive ports.}
  \label{fig:calib_setup}
\end{figure}

\noindent\textbf{Splitter Calibration.}
This paper performs splitter calibration to remove fixed, frequency-dependent phase offsets among the O-RU receive RF chains.
As shown in Fig.~\ref{fig:calib_setup}, splitter calibration divides a single uplink SRS four ways and simultaneously feeds it to all O-RU receive ports.
Because every receive port is fed the same signal, the phase offsets observed among ports can be measured as phase errors among the O-RU receive RF chains.

% Delete this figure if space is insufficient.

An Ettus Research USRP N320 running the OAI \cite{nikaein2014openairinterface} software UE generated the 100-MHz calibration signal.
A Werbel Microwave WM4PD-0.5-18-S divided the signal four ways.
Each splitter output was connected to an O-RU receive port using cables from the same manufacturer with the same model and length.
This paper assumes that differences among the splitter outputs and among the cable RF responses are negligible and treats the observed inter-port phase offsets as phase offsets among the O-RU receive RF chains.

Let \(H_{m,n}^{\mathrm{cal}}[k]\) denote the calibration CSI at receive port \(m\), observed SRS tone \(k\), and SRS occasion \(n\).
The phase offset relative to receive port 0 is defined as
\begin{equation}
  \Delta\phi_{m,n}^{\mathrm{cal}}[k]
  \coloneqq
  \operatorname{unwrap}
  \left(%
    \arg H_{m,n}^{\mathrm{cal}}[k]
    -
    \arg H_{0,n}^{\mathrm{cal}}[k]
  \right).
  \label{eq:calibration_phase_difference}
\end{equation}
Here, \(m \in \{0,1,2,3\}\), and \(\Delta\phi_{0,n}^{\mathrm{cal}}[k]=0\) for the reference port.

\begin{figure}[tbp]
  \centering
  \includegraphics[width=\linewidth]{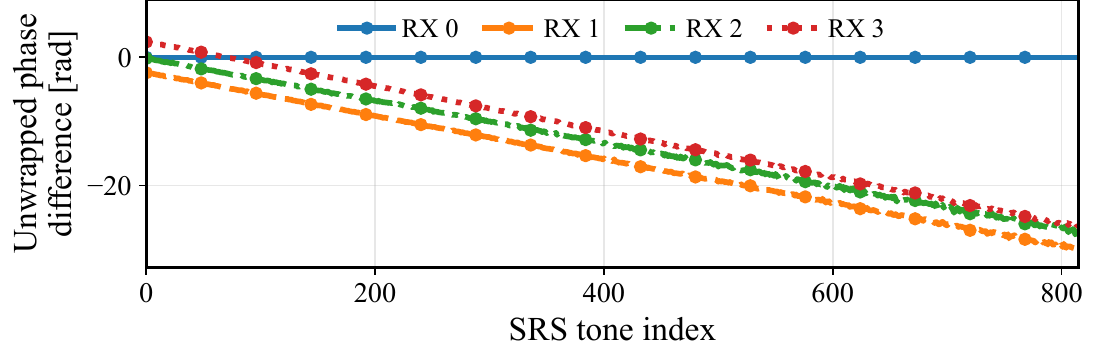}
  \caption{Phase offsets relative to receive port 0 acquired during splitter calibration.
  The first of the 100 calibration SRS occasions is shown over all 816 observed tones in the 100-MHz channel.
  Despite the identical uplink SRS input, ports 1--3 exhibit nonzero, frequency-dependent phase offsets.}
  \label{fig:ru0_splitter_calib_response}
\end{figure}

Fig.~\ref{fig:ru0_splitter_calib_response} shows the phase offsets for one SRS occasion acquired during splitter calibration.
The horizontal axis is the observed SRS tone index, and the vertical axis is the unwrapped phase offset of each receive port relative to receive port 0.
Because the same signal is fed to all four receive ports, the inter-port phase offsets should ideally be zero for every tone.
However, the phase offsets of ports 1--3 are not centered at zero and vary with tone index.

These inter-port phase offsets must be removed before estimating AoA and ToF.
Because AoA estimation uses inter-port phase differences, fixed phase offsets caused by the receive RF chains directly affect the AoA estimates.
Because ToF estimation uses phase variation across frequency, the frequency-dependent phase offsets shown in Fig.~\ref{fig:ru0_splitter_calib_response} can introduce systematic errors into the ToF estimates.
Therefore, splitter calibration determines a phase correction for each receive port, which is subtracted from the CSI acquired during evaluation.

This paper takes the circular mean of the phase offsets in Eq.~\eqref{eq:calibration_phase_difference} over \(N_{\mathrm{cal}}=100\) consecutive SRS occasions, spanning approximately one second, to obtain the phase correction for receive port \(m\):
\begin{equation}
  \widehat{\phi}_{m}^{\mathrm{cal}}[k]
  \coloneqq
  \arg\!\left(
    \frac{1}{N_{\mathrm{cal}}}
    \sum_{n=1}^{N_{\mathrm{cal}}}
    \exp\!\left(\mathrm{j}\Delta\phi_{m,n}^{\mathrm{cal}}[k]\right)
  \right).
  \label{eq:calibration_phase_average}
\end{equation}
To apply the phase correction obtained from Eq.~\eqref{eq:calibration_phase_average}, let \(H_m^{\mathrm{obs}}[k]\) denote the CSI acquired at receive port \(m\) during evaluation; the calibrated CSI is given by
\begin{equation}
  \widetilde{H}_m[k]
  \coloneqq
  H_m^{\mathrm{obs}}[k]
  \exp
  \left(%
    -\mathrm{j}
    \widehat{\phi}_{m}^{\mathrm{cal}}[k]
  \right).
  \label{eq:apply_phase_calibration}
\end{equation}

To suppress residual amplitude variations across receive ports and tones while preserving the phase structure used for AoA and ToF estimation, each phase-calibrated CSI coefficient is normalized to unit magnitude as
\begin{equation}
  H_m^{\mathrm{unit}}[k]
  \coloneqq
  \frac{\widetilde{H}_m[k]}
       {\lvert\widetilde{H}_m[k]\rvert}.
  \label{eq:unit_magnitude_csi}
\end{equation}
The subsequent AoA and ToF estimators use \(H_m^{\mathrm{unit}}[k]\) in place of \(\widetilde{H}_m[k]\).

%% file: 04_evaluation/eval_07.tex
\section{Evaluation}

\begin{figure}[tbp]
  \centering
  \begin{subfigure}[b]{0.49\linewidth}
    \centering
    \includegraphics[width=\linewidth]{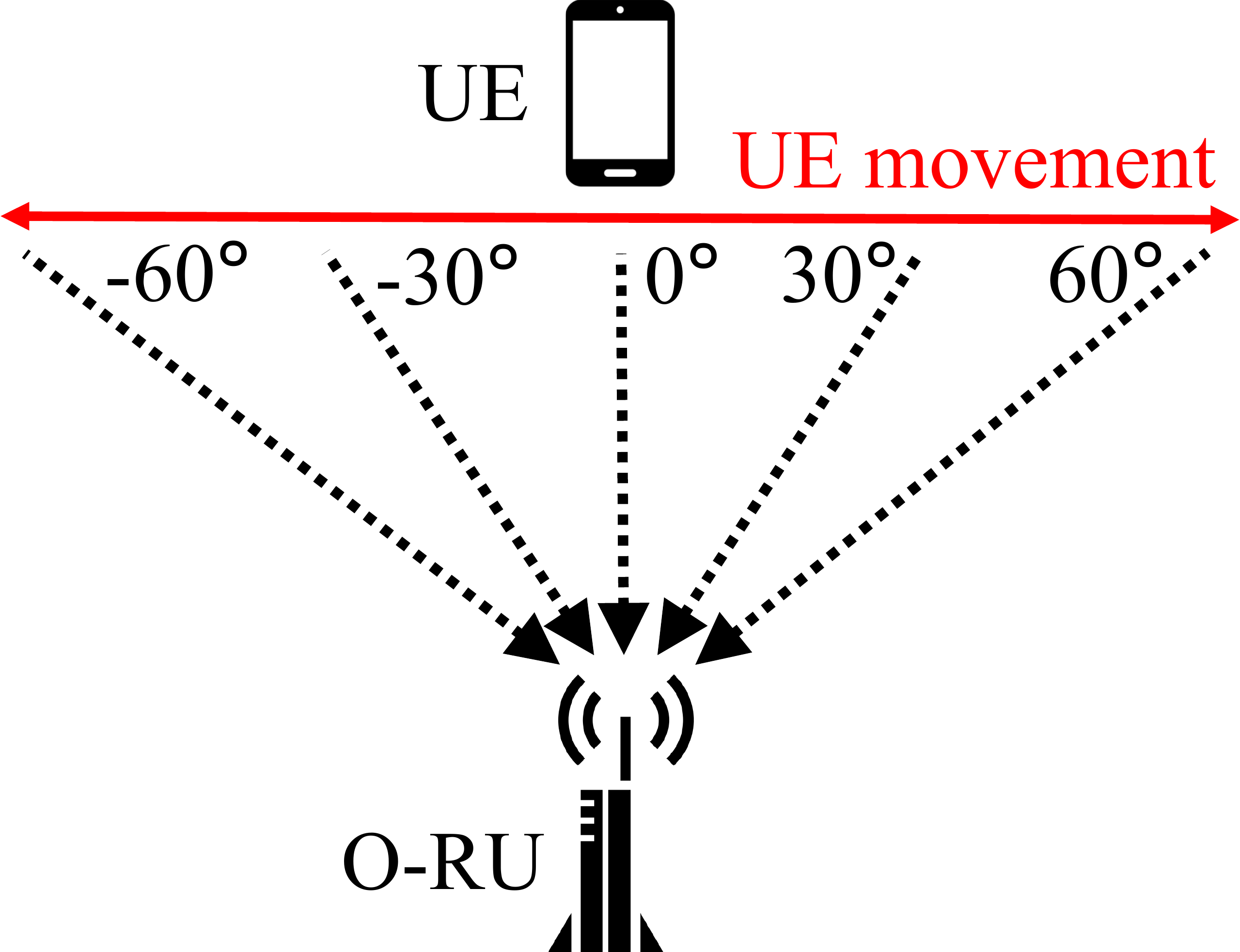}
    \caption{AoA evaluation under angle variation.}
    \label{fig:angle_variation_setup}
  \end{subfigure}
  \hfill
  \begin{subfigure}[b]{0.49\linewidth}
    \centering
    \includegraphics[width=\linewidth]{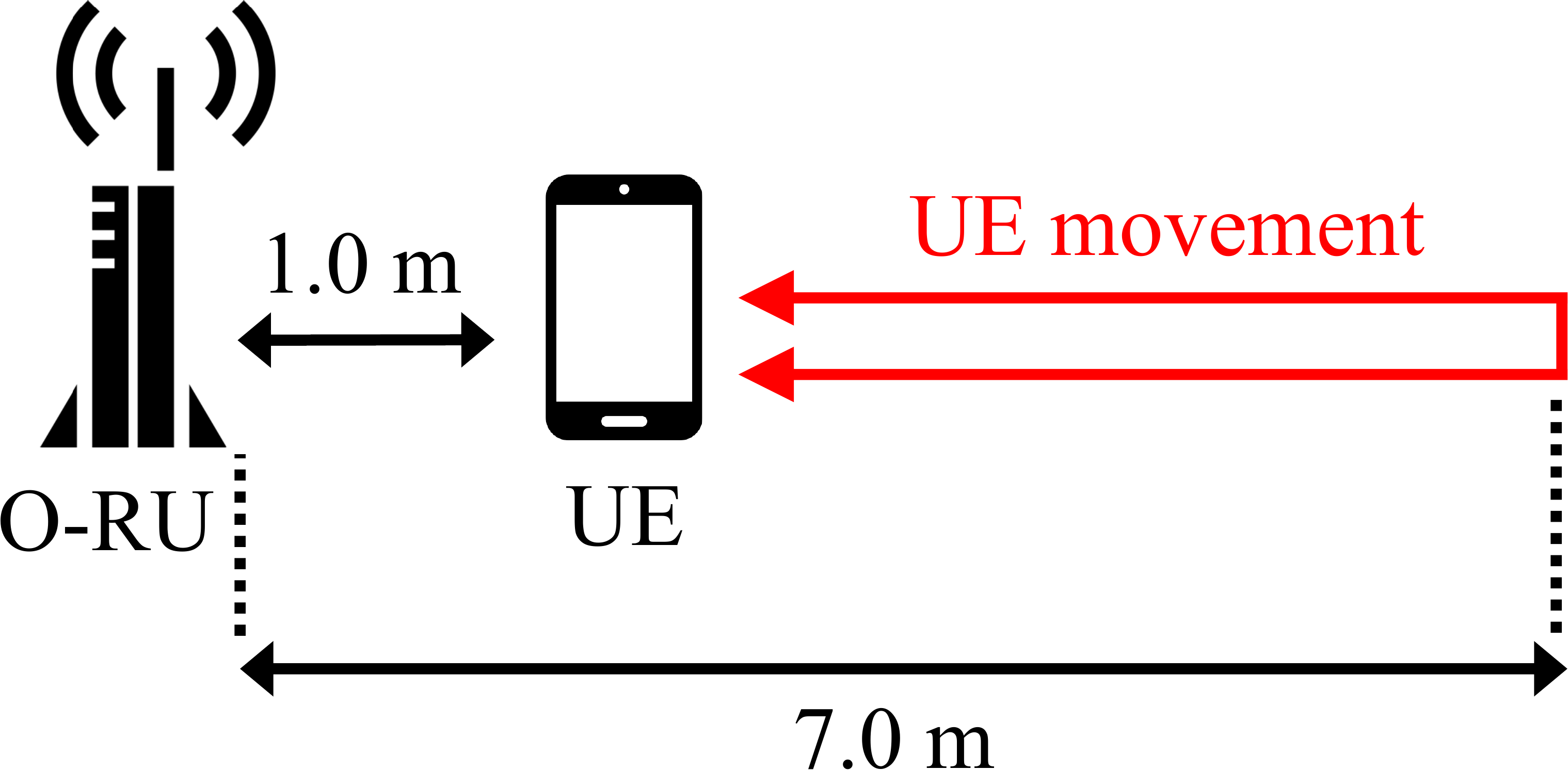}
    \caption{ToF evaluation under distance variation.}
    \label{fig:distance_variation_setup}
  \end{subfigure}
  \caption{Overview of the motion trajectories used for evaluation.
  In (a), the UE is moved laterally to vary its AoA; in (b), the UE is moved along the O-RU boresight to vary the transmitter--receiver distance.}
  \label{fig:evaluation_trajectories}
\end{figure}

This paper evaluates AoA tracking under changes in UE angle and ToF tracking under changes in transmitter--receiver distance.
To validate the effectiveness of splitter calibration, the same acquired CSI is compared with and without the phase correction in Eq.~\eqref{eq:apply_phase_calibration}.
These conditions are hereafter referred to as ``without splitter calibration'' and ``with splitter calibration,'' respectively.
Both conditions normalize each CSI coefficient to unit magnitude before estimation as in Eq.~\eqref{eq:unit_magnitude_csi}; the comparison therefore isolates the inter-port phase correction.
For each SRS occasion, each method uses the location of the maximum in its 2D MUSIC spectrum or 2D FFT power map as the estimate.
In both experiments, an experimenter manually moved the UE at an approximately constant speed.
The time-varying UE position was not measured externally; instead, the reference trajectory was computed from the endpoints and duration of each segment under the assumption of constant-speed motion within the segment.
The accompanying dataset and Python scripts enable reproduction of the figures and statistics.
Fig.~\ref{fig:evaluation_trajectories} shows the angle-variation and distance-variation trajectories used for evaluation.

\subsection{AoA Tracking under Angle Variation}

The angle-variation experiment evaluates AoA tracking as the UE moves laterally along the trajectory shown in Fig.~\ref{fig:evaluation_trajectories}(\subref{fig:angle_variation_setup}).
The UE and O-RU antennas were placed 1\,m above the floor, and an experimenter manually moved the UE laterally over an AoA range from \(-60^\circ\) to \(60^\circ\).
The trajectory comprised two round trips, \(-60^\circ\rightarrow60^\circ\rightarrow-60^\circ\rightarrow60^\circ\rightarrow-60^\circ\), with a total duration of 80\,s.
The reference AoA from the O-RU at each time was calculated from the endpoint positions and duration of each motion segment.

\begin{figure}[tbp]
  \centering
  \includegraphics[width=\linewidth]{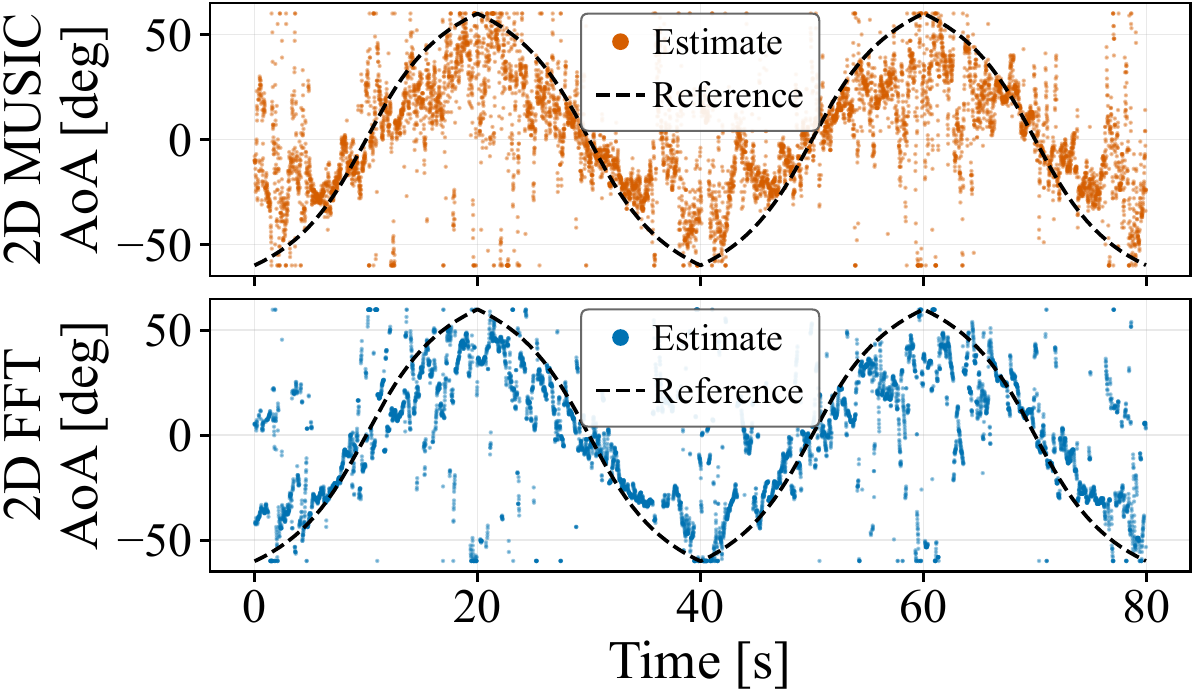}
  \caption{Time variation in AoA under angle variation with splitter calibration.
  The upper and lower panels show the peak AoA estimates from 2D MUSIC and 2D FFT, respectively, overlaid on the reference AoA (black dashed line).}
  \label{fig:aoa_tracking}
\end{figure}

Fig.~\ref{fig:aoa_tracking} shows the time variation in AoA obtained with splitter calibration.
The peak AoA estimates from both 2D MUSIC and 2D FFT tend to track the back-and-forth variation in the reference AoA.

\begin{figure}[tbp]
  \centering
  \includegraphics[width=\linewidth]{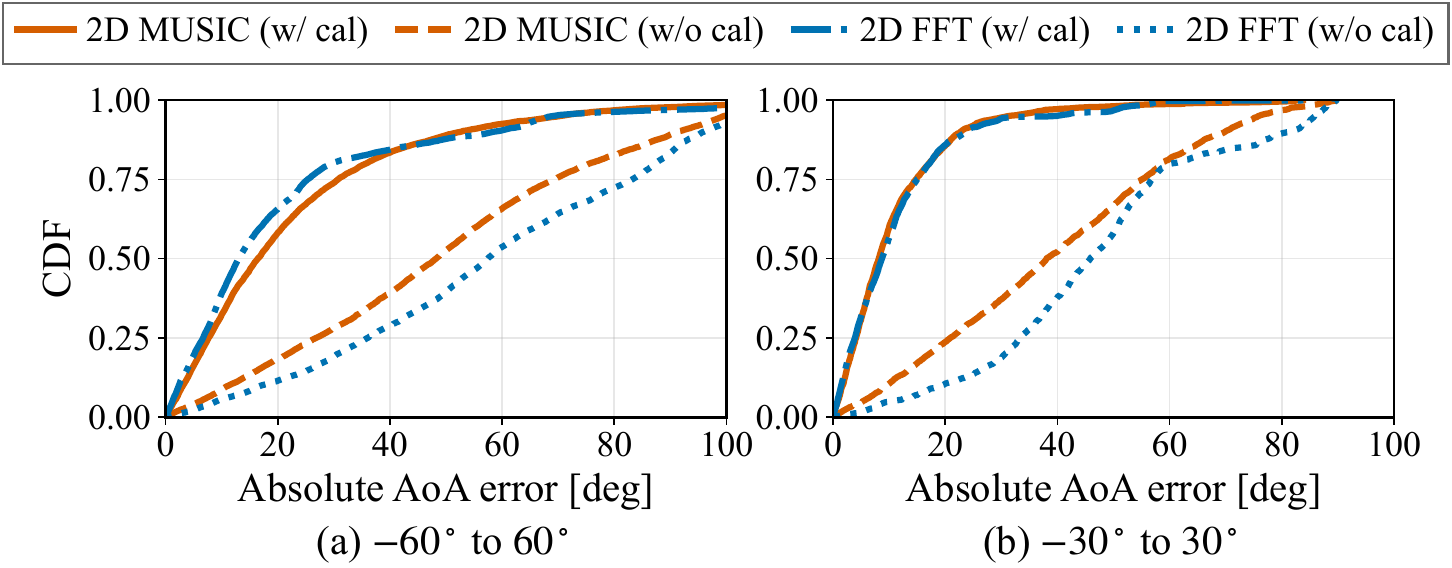}
  \caption{CDFs of the absolute AoA error with and without splitter calibration.
  Each panel uses SRS occasions within the indicated reference-AoA range.
  Solid and dash-dotted lines denote 2D MUSIC and 2D FFT with calibration; dashed and dotted lines denote the corresponding methods without calibration.}
  \label{fig:aoa_error_cdfs}
\end{figure}

To quantify the effectiveness of splitter calibration, the Cumulative Distribution Function (CDF) and Mean Absolute Error (MAE) of the absolute error between the estimated and reference AoAs are computed over the SRS occasions.
Fig.~\ref{fig:aoa_error_cdfs} shows the CDFs of the absolute AoA error with and without splitter calibration.
Over the \(-60^\circ\) to \(60^\circ\) range, the MAEs without splitter calibration were \(\AoAMusicUncalFull^\circ\) for 2D MUSIC and \(\AoAFftUncalFull^\circ\) for 2D FFT.
With splitter calibration, the respective MAEs decreased to \(\AoAMusicCalFull^\circ\) and \(\AoAFftCalFull^\circ\).
Over the \(-30^\circ\) to \(30^\circ\) range, the MAEs without splitter calibration were \(\AoAMusicUncalCentral^\circ\) for 2D MUSIC and \(\AoAFftUncalCentral^\circ\) for 2D FFT.
With splitter calibration, the respective MAEs decreased to \(\AoAMusicCalCentral^\circ\) and \(\AoAFftCalCentral^\circ\).
These results confirm that splitter calibration, which compensates for phase offsets among the receive RF chains, reduces the AoA estimation errors of both methods.

\subsection{ToF Tracking under Distance Variation}

The distance-variation experiment evaluates ToF tracking as the transmitter--receiver distance changes along the O-RU boresight, as shown in Fig.~\ref{fig:evaluation_trajectories}(\subref{fig:distance_variation_setup}).
The UE and O-RU antennas were placed 1\,m above the floor, and an experimenter manually moved the UE along the O-RU boresight.
The transmitter--receiver distance was varied over two round trips during 80\,s, following \(1\,\mathrm{m}\rightarrow7\,\mathrm{m}\rightarrow1\,\mathrm{m}\rightarrow7\,\mathrm{m}\rightarrow1\,\mathrm{m}\).
The reference distance at each time was linearly interpolated from the endpoint distances and duration of each motion segment.
Because the estimated delay contains an unknown offset caused by common hardware delays and other sources, this experiment evaluates changes in relative ToF corresponding to changes in the reference distance.

\begin{figure}[tbp]
  \centering
  \captionsetup{skip=2pt}
  \includegraphics[width=\linewidth]{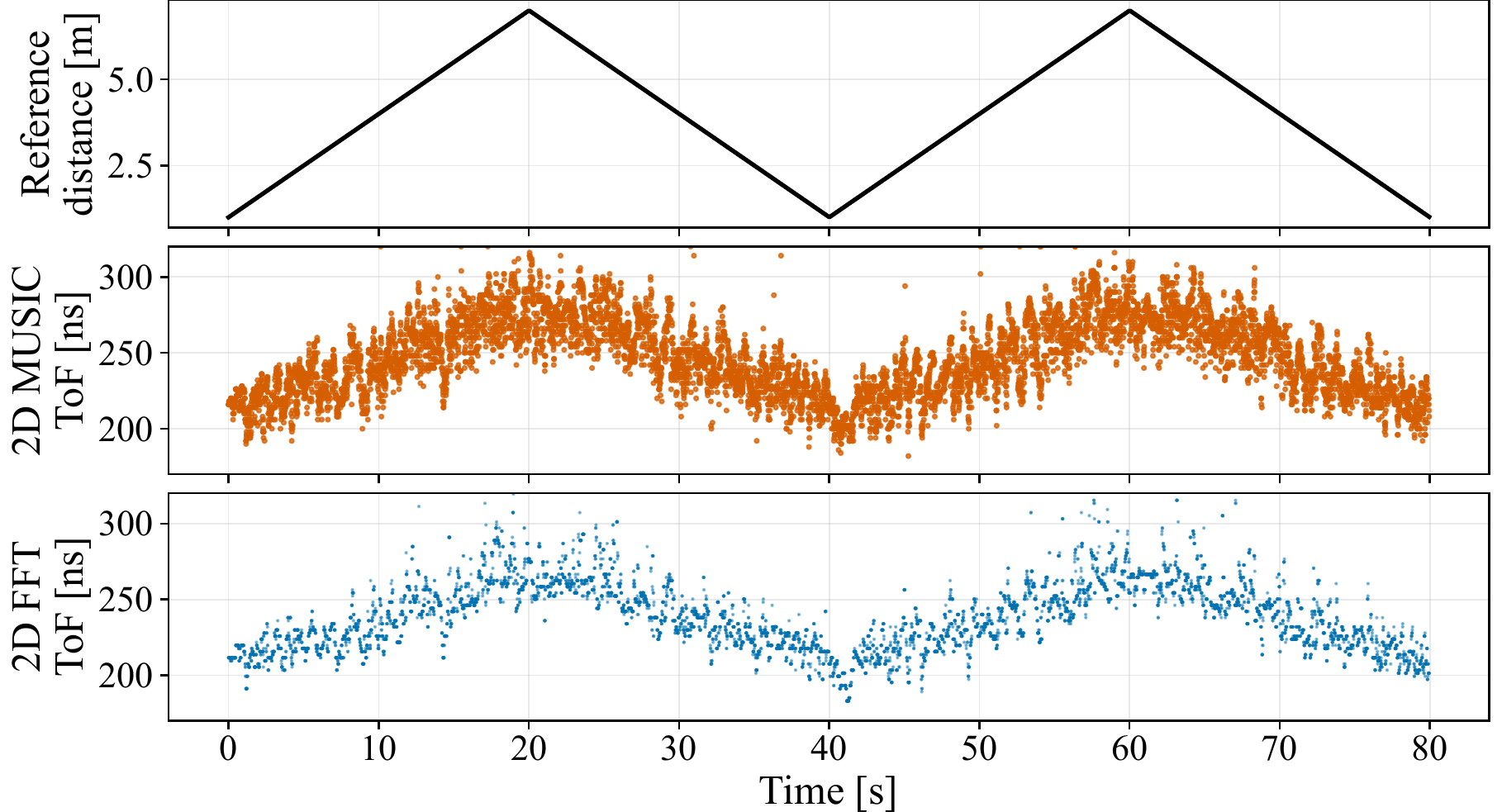}
  \caption{Reference distance and peak relative-ToF estimates from 2D MUSIC and 2D FFT under distance variation with splitter calibration.}
  \label{fig:tof_tracking}
\end{figure}

Fig.~\ref{fig:tof_tracking} shows the time variation in the reference distance and ToF obtained with splitter calibration.
The peak ToF estimates from 2D MUSIC and 2D FFT vary over time in correspondence with the back-and-forth changes in the reference distance.

The relationship between the reference distance and the estimated ToF was quantified using the Pearson correlation coefficient, computed over SRS occasions with finite ToF estimates.
Without splitter calibration, the correlation coefficients were \ToFMusicUncalCorr{} for 2D MUSIC and \ToFFftUncalCorr{} for 2D FFT, whereas with splitter calibration, they were \ToFMusicCalCorr{} and \ToFFftCalCorr{}, respectively.
Although splitter calibration slightly increased the correlation coefficients for both methods, the improvement was less pronounced than that observed for AoA estimation.
These results indicate that the ToF estimates obtained by both methods track changes in the transmitter--receiver distance regardless of splitter calibration.

To quantify ToF-derived distance errors, an idealized serving-link round-trip model is considered: downlink synchronization to the serving O-RU's SSB and uplink SRS propagation contribute twice the one-way propagation delay \cite{3gpp2022TS138211,3gpp2022TS138213,bernazzoli2026runoran}.
Let \(\widehat{\tau}_i\) be the estimated delay, \(D_i\) the reference distance at SRS occasion \(i\), and \(c\) the speed of light.
With the delay scale fixed at one-half, a constant offset is fitted to the complete reference trajectory for each method and calibration condition as
\begin{equation}
  \widehat{b}_{\tau}
  =
  \frac{1}{N_{\mathrm{eval}}}
  \sum_{i=1}^{N_{\mathrm{eval}}}
  \left(\frac{\widehat{\tau}_i}{2}-\frac{D_i}{c}\right).
  \label{eq:tof_global_offset}
\end{equation}
Here, \(N_{\mathrm{eval}}\) is the number of finite estimate--reference pairs.
The offset-aligned delay and distance estimates are
\begin{equation}
  \widehat{\tau}_i^{\mathrm{one}}
  = \frac{\widehat{\tau}_i}{2}-\widehat{b}_{\tau},
  \qquad
  \widehat{D}_i=c\widehat{\tau}_i^{\mathrm{one}}.
  \label{eq:tof_oneway_distance}
\end{equation}

\begin{figure}[tbp]
  \centering
  \includegraphics[width=\linewidth]{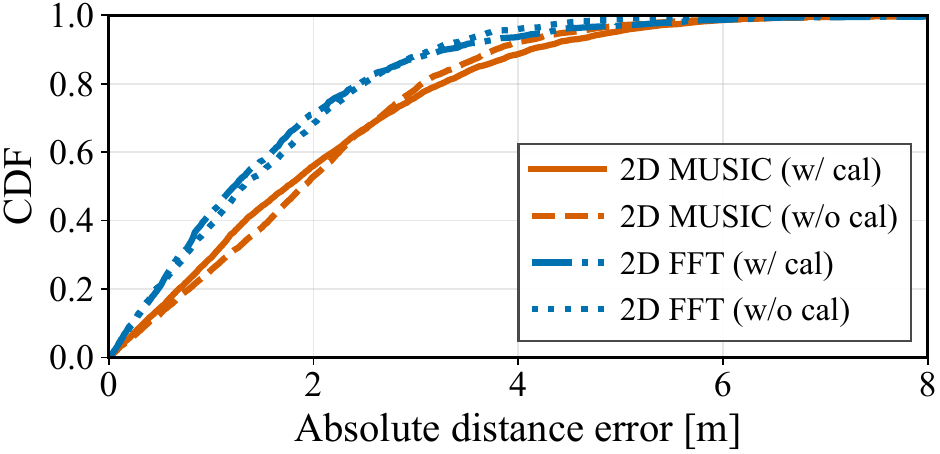}
  \caption{CDFs of absolute distance error with and without splitter calibration after one-half delay scaling and constant-offset alignment to the reference trajectory.}
  \label{fig:tof_error_cdf}
\end{figure}

The CDF and MAE of \(\lvert\widehat{D}_i-D_i\rvert\) are computed over the SRS occasions.
Fig.~\ref{fig:tof_error_cdf} shows the CDFs with and without splitter calibration.
Without splitter calibration, the distance MAEs are \ToFMusicUncalMae\,m for 2D MUSIC and \ToFFftUncalMae\,m for 2D FFT.
With splitter calibration, the respective distance MAEs are \ToFMusicCalMae\,m and \ToFFftCalMae\,m.

% Discontinuous jumps in the ToF time series may be affected by 5G NR uplink timing adjustments.
% In 5G NR, the Timing Advance Command MAC Control Element adjusts the UE uplink transmission timing \cite{3gpp2022TS138321}.
% In hardware implementations, IQ-sample timing adjustments such as \texttt{iq\_shift\_to\_apply} may occur in addition to TA commands.
% Therefore, these timing adjustments may discontinuously change the CSI phase slope across frequency and contribute to jumps in the peak ToF estimate.

%% file: 05_conclusion/conclusion_03.tex
\section{Conclusion}

This paper experimentally demonstrated that AoA and relative ToF can be extracted from uplink SRS-derived CSI in a 5G testbed compliant with O-RAN Split~7.2 using a COTS UE and a COTS O-RU.
The angle-variation and distance-variation experiments confirmed that the 2D MUSIC and 2D FFT estimates track changes in the UE angle and transmitter--receiver distance and that splitter calibration reduces AoA estimation errors by compensating for phase offsets among the receive RF chains.
Future work will validate the system using multiple O-RUs and improve its estimation accuracy.